\documentclass[superscriptaddress,nofootinbib,preprint,showpacs]{revtex4}
\usepackage[latin1]{inputenc}
\usepackage{graphicx, fancybox}
\usepackage{amssymb}
\usepackage{color}
\usepackage{float}
\usepackage{amsmath}
\usepackage{amsfonts}
\usepackage{dcolumn}
\usepackage{hyperref}
\usepackage{amsthm}
\usepackage{comment}
\usepackage{color}
\usepackage{bm}
\usepackage{mathrsfs}

\def\3nab{\tilde{\nabla}}

\def\be {\begin{equation}}
\def\ee {\end{equation}}
\def\bq {\begin{eqnarray}}
\def\eq {\end{eqnarray}}
\def\bs {\begin{subequations}}
\def\es {\end{subequations}}

\newtheorem{thm}{Theorem}

\newcommand{\barray}{\begin{array}}
	\newcommand{\earray}{\end{array}}

\begin{document}
	
	\title{Charged models in EGB Gravity}
	\author{S. L. Manyathi}
	 \email{220019006@stu.ukzn.ac.za}
 \affiliation{Astrophysics Research Centre, Discipline of Mathematics, University of KwaZulu-Natal, Private Bag X54001, Durban 4000, South Africa}
 \author{S. D. Maharaj}
 \email{maharaj@ukzn.ac.za }
 \affiliation{Astrophysics Research Centre, Discipline of Mathematics,  University of KwaZulu-Natal, Private Bag X54001, Durban 4000, South Africa}
\author{K. S Govinder}
\email{govinder@ukzn.ac.za}
\affiliation{Astrophysics Research Centre, Discipline  of Mathematics, University of KwaZulu-Natal, Private Bag X54001, Durban 4000, South Africa}

	\begin{abstract}
We have studied charged gravitating models in Einstein-Gauss-Bonnet (EGB) gravity. Our analysis involves the charged condition of pressure isotropy which is an Abel differential equation of the second kind. Separability of the governing equation leads to two new families of exact solutions. The first family generates explicit forms of the two potentials which do not contain any earlier models. The second family yields two categories of implicit solutions which contain the Naicker {\it et al} (Eur. Phys. J. C {\bf 83}, 343 (2023)) model as a special case. In general, this family involves the Lambert special function. A particular interior spacetime is matched to the exterior Boulware-Deser-Wiltshire metric, and graphical plots demonstrate physically reasonable behaviour. \\

	\end{abstract}
	
	\maketitle
	%%%%%%%%%%%%%%%%%%%%%%%%%%%%%%%%%%%%%%%%%	
	\section{Introduction}
Lovelock theory, introduced by David Lovelock in 1971, is a natural generalisation of the well known theory of Albert  Einstein, called general relativity, to higher dimensional spacetime. Of particular interest is second order Lovelock theory known as Einstein-Gauss-Bonnet (EGB) gravity \cite{L1971}. EGB gravity extends the standard Einstein-Hilbert action by including an additional Gauss-Bonnet term which is quadratic in the Riemann tensor, Ricci tensor and Ricci scalar. This leads to new and modified field equations that contain additional curvature contributions compared with general relativity, while remaining second order quasilinear differential equations. Furthermore, these additional terms introduce corrections that become relevant at high energies, making Gauss-Bonnet essential for exploring modifications to classical gravity in string theory and other physical models. The geometrical aspects of EGB theory has been widely analysed in several studies including Boulware and Deser \cite{ BD1985} who first studied higher dimensional vacuum solutions analogous to the Schwarzchild exterior spacetime from general relativity. Anabalon {\it et al} \cite{ADMST2009} found an exact solution in five dimensions with the Kerr-Schild ansatz in EGB gravity.  Subsequently, many exact solutions have been reported in EGB gravity including the first variable density solutions obtained by Chilabwe {\it et al} \cite{CHM2015},  Hansraj {\it et al} \cite{HCM} and Maharaj {\it et al }\cite{MHC}. In the limit where the Gauss-Bonnet coupling constant vanishes, the field equations reduce to those of  standard general relativity.

The applications of EGB gravity to compact stellar objects has received much attention, particularly in investigating the effect of higher order curvature corrections on compact objects. In contrast to general relativity, the additional Gauss-Bonnet contribution modifies the gravitational field equations and can therefore influence the physical properties of stellar configurations. For instance,  Bhar {\it et al} \cite{BGS2017} utilised the Krori-Barua ansatz to model compact stars in EGB gravity, and found that the resulting configurations exhibit higher central pressure and energy density than their general relativistic counterparts. Further investigation by Bhar and Govender \cite{BG2019} incorporated electromagnetic effects and showed  that the Gauss-Bonnet coupling parameter influences the charge distribution within compact stellar structures, with the charge density increasing as the coupling parameter increases. This behaviour highlights a distinction between EGB gravity and general relativity. These findings suggest that the higher order curvature contributions can significantly modify the physical properties of compact objects and should therefore be taken into account when constructing stellar models.  These ideas were further investigated by  Maurya {\it et al} \cite{MSG2022,MSGR2023,MKCEM2025} and Zubair {\it et al} \cite{ZFBA2024}. The electromagnetic field is a crucial factor to include in the analysis of a gravitating sphere in EGB gravity.

In this study, we focus on the charged condition of pressure isotropy, which arises from the requirement of equal radial and tangential pressures. This condition takes the form of the Abel differential equation of the second kind  in the gravitational potentials $y$ and $Z$. Note that Abel equations are difficult to solve and there are no known general solutions. Several exact solutions to the pressure isotropy condition have been obtained in EGB gravity by choosing specific forms of the gravitational potentials. In particular, the choice $y=\sqrt{x}$, has been investigated in many cases, leading to different classes of exact solutions (Hansraj and Mkhize \cite{HM2020}, Naicker  {\it et al} \cite{NMB2023 N,NMB 2023}, Ismail  {\it et al} \cite{IMB2024},  Manyathi {\it et al} \cite{MMG2026}). Naicker  {\it et al} \cite{NMB 2023} transformed the charged condition of pressure isotropy into a canonical differential equation and developed a solution generating algorithm which yields implicit solutions for $N\geq4$ for the first time. They also obtained particular exact solutions in terms of elementary functions. Recently, Manyathi  {\it et al} \cite{MMG2026} considered a different approach based on the separability of the canonical equation. Unlike approaches in which the electromagnetic field is specified beforehand, they allowed the separability condition to determine its admissible form. This led to new classes of solutions and correspondingly new forms of the electromagnetic field. These studies demonstrate that different approaches that can be adopted to integrate the charged condition of pressure isotropy and motivate the search for further classes of exact solutions in EGB gravity.
 
Existing studies on the charged condition of pressure isotropy are the result of the particular choice $y=\sqrt{x}$. Although this choice has provided several interesting models, it is worthwhile to investigate more general forms of the gravitational potential. New forms of $y$ may reveal interesting dynamical features not present in models with $y=\sqrt{x}$. In this present work, we adopt the more general choice $y=x^m$ and investigate the resulting charged pressure isotropy equation. This leads to two new distinct classes of solutions. The first class comprises new explicit solutions that do not contain existing solutions. The second class yields implicit solutions that are in the same vein as the known solution of Naicker {\it et al} \cite{NMB 2023}. We also examine the physical properties of the resulting models by analysing the energy density, pressure and electromagnetic field for selected potentials $y$ and $Z$.

	\section{EGB gravity}
	We first introduce an action that is required  to generate the field equations in Einstein-Gauss-Bonnet (EGB) gravity. The Einstein-Hilbert action generates  the Einstein field equations in $N$ dimensions. Modifying this action leads to the Gauss-Bonnet action which produces the EGB field equations. The Gauss-Bonnet action in $N$ dimensions has the form
	\begin{eqnarray}
		S=\int \sqrt{-g}\biggl[\frac{1}{2}(R-2\Lambda +\alpha L_{GB})\biggr]d^N x+S_{matter},
	\end{eqnarray} 
where $g$ is the determinant of the metric tensor $\boldsymbol{g}$, $\alpha$ is the Gauss-Bonnet coupling constant, $R$ is the Ricci scalar, $\Lambda$ is the cosmological constant and $L_{GB}$ is the Gauss-Bonnet invariant.
	The advantage of this action is that the field equations turn out to be second order differential equations which are quasilinear in the highest derivative. Furthermore, the Gauss-Bonnet term makes no contribution in spacetime dimensions  $N\leq4$. Detailed discussions on the geometry of Lovelock theories are contained in the studies of Deruelle \cite{D1989}, Deurelle and Farina-Busto \cite{DF1990} and Padmanabhan and Kothawala \cite{PK2013}.
	
The Lovelock tensor $\boldsymbol{H} $ contains higher order curvature terms with components  given by
	\begin{eqnarray}
		H_{ab}=g_{ab}L_{GB}-4RR_{ab}+8R_{ac}R^c{}_b+8R^{cd}R_{acbd}-4R_a{}^{cde} R_{bcde},\label{eq96}
	\end{eqnarray}
	where the Gauss-Bonnet term is given by
	\begin{equation}
		L_{GB}=R^2+R_{abcd} R^{abcd}-4R_{cd} R^{cd}\label{eq9}.
	\end{equation}
	Note that the Lovelock term above is  quadratic in the Riemann tensor, Ricci tensor and the Ricci scalar.
For charged matter distributions, we consider the contribution of the electromagnetic field to the total energy momentum tensor. The Faraday tensor $\boldsymbol{F}$ is defined in terms of the electromagnetic potential ${\boldsymbol{A}}$ by 
	\begin{equation}
		F_{ab}=A_{b;a}-A_{a;b}\label{eq1}.
	\end{equation}
Note that the Faraday tensor is skew-symmetric.	The field electromagnetic matter tensor $\boldsymbol{E}$ is defined using the Faraday tensor and the metric tensor as 
	\begin{equation}
		E_{a b}= \frac{1}{\mathscr{A}_{N-2}}\left(F_{ac} F_b ^c-\frac{1}{4} g_{ab} F_{cd} F^{cd}\right),\label{eq2} 
	\end{equation}
	where $\mathscr{A}_{N-2}$ represents the total surface area  denoted by
	\begin{equation}
		\mathscr{A}_{N-2}= \frac{2 \pi^\frac{N-1}{2}}{\Gamma\hspace{1mm}(\frac{N-1}{2})}\label{eq3}.
	\end{equation}
	%In $4$-dimensions we obtain
	%\begin{eqnarray}
		%\mathscr{A}_2=\frac{1}{4 \pi}.
	%\end{eqnarray}
	In the above, $\Gamma$ is the Gamma function defined by
	%$\Gamma \left(\frac{N-1}{2}\right)$ is defined by 
	\begin{eqnarray}
		\Gamma \biggl(\frac{N-1}{2}\biggr)=\biggl(\frac{N-1}{2}-1\biggr)! .
	\end{eqnarray}
The total energy momentum tensor $\boldsymbol{\mathscr{T}}$  of a charged barotropic matter is defined by 
	\begin{equation}
		\mathscr{T}_{ab}=T_{ab}+E_{ab}\label{eq7},
	\end{equation}
where $\boldsymbol{E}$ is given by (\ref{eq2}), and $\boldsymbol{{T}}$ for a perfect fluid is given as follows
%(\ref{eq2}) and $T_{ab}$ is defined by 
	%The energy momentum tensor for neutral matter is defined by 
	\begin{eqnarray}
	T_{ab}=(\rho+p)u_au_b+pg_{ab}.\label{eq101}
\end{eqnarray}	
 In the above $\boldsymbol{{T}}$ is the energy momentum tensor for neutral matter, $\rho$ is the energy density, $p$ is the isotropic pressure, $\boldsymbol{{u}}$ is the comoving fluid velocity which is unit and timelike ($u^au_a=-1$).
In the presence of charge, the electromagnetic field is governed by Maxwell's equations, which are expressed covariantly as
\begin{subequations} \label{eq4}
\begin{eqnarray}
F_{ab;c}+F_{bc;a}+F_{ca;b}&=&0,\\
F^{ab}{}_{;b}&=&\mathscr{A}_{N-2} J^a,
\end{eqnarray}
\end{subequations}
where $\boldsymbol{J}$ is the current density for a non-conducting fluid  given by
\begin{equation}
J^a= \sigma u^a,\label{eq5} 
\end{equation}
and $\sigma$ is the proper charge density.

%The total energy momentum tensor $\boldsymbol{\mathscr{T}}$ is defined by 
	%\begin{equation}
		%\mathscr{T}_{ab}=T_{ab}+E_{ab}\label{eq7},
	%\end{equation}
	%where $T_{ab}$ is given by equation (\ref{eq101}) and $E_{ab}$ is given by (\ref{eq2}).\\
	The EGB field equations for charged matter are derived in the form
	\begin{eqnarray}
		G_{ab}-\frac{\alpha}{2} H_{ab}=\kappa_{N} \mathscr{T}_{ab}.\label{eq103}
	\end{eqnarray}
In the above,  $\kappa_N$ is the coupling constant defined by
\begin{eqnarray}
 \kappa_{N}= \frac{2(N-2)\hspace{1mm} \pi^\frac{N-1}{2}G}{c^4 (N-3) \Gamma(\frac{N-1}{2})},\label{eq99}
\end{eqnarray}
 where $G$ is the Newtonian gravitational constant and $c$ is the speed of light.  In four dimensions we have 
 \begin{equation}
 \kappa_{4}=\frac{8 \pi G}{c^4},
 \end{equation}
with values of $\kappa_N$ changing for higher dimensions $N\geq5$.

 To model a charged gravitating body, we need to solve the EGB field equations (\ref{eq103}) together with Maxwell's equations (\ref{eq4}), as the system
	\begin{subequations}\label{eq21}
		\begin{eqnarray}
			G_{ab}-\frac{\alpha}{2} H_{ab}&=&\kappa_N \hspace{1mm}\mathscr{T}_{ab},\\
			F_{ab;c}+F_{bc;a}+F_{ca;b}&=& 0,\\
			F^{ab}{}_{;b}&=&\mathscr{A}_{N-2} J^a,
		\end{eqnarray}
	\end{subequations}
which is a nonlinear system of differential equations.

%	In the absence of charge, we obtain the EGB field equations in the form  (\ref{eq103}) for a neutral fluid.
	\section{Field equations}
	%We consider the case of static spherically symmetric fluids. The interior spherically symmetric static stellar manifold in $N$-dimensions has the metric
	As we are modelling a dense star we specify the spacetime geometry to be static and spherically symmetric with local coordinates $(x^a) = (t,r,\theta_1,\theta_2,\ldots,\theta_{N-2})$. The field equations can be written in several coordinate systems \cite{SMH2003}. 
Using the Bannerji and Durgapal \cite{BD1983} coordinates, the line element for a spherically symmetric static spacetime in $N$ dimensions is given by
	\begin{equation}
		%ds^2=-e^{2v(r)}dt^2+e^{2\lambda(r)}dr^2+r^2d\Omega^2 _{N-2}\label{eq12},
	ds^2=-y(x)^2dt^2+\frac{1}{4xZ(x)}  dx^2+xd\Omega^2_{(N-2)},\label{eq12}
	\end{equation}
	where $y(x)$ and $Z(x)$ are the gravitational potentials.  The component $d\Omega^2_{(N-2)}$ describes the $(N-2)$-sphere given by
	%The $(N-2)$-sphere  is given by 
	%\begin{eqnarray}
	%d\Omega^2 _2= d\theta^2+\sin^\theta d\phi^2.
	%\end{eqnarray}
	
	\begin{equation}
		d\Omega^2_{(N-2)}=\sum_{i=1} ^{N-2}\Biggl[\prod_{j=1} ^{i-1}\sin^{2}\hspace{1mm}(\theta_j)\Biggr](d\theta_i)^2.\label{eq13}
	\end{equation}
	The 2-sphere has the  simple form  $(d\Omega_2)^2= (d\theta_1)^2+\sin^2\theta_1 (d\theta_2)^2$. 
	For a static charged gravitating body, the electromagnetic potential $\boldsymbol{A}$ is chosen in the form
	\begin{equation}
		A_a=\hspace{1mm}(\phi(r),0,0,0, \dots,0),\label{eq14}
	\end{equation}
consistent with spherical symmetry. Then the  nonzero component of the Faraday tensor is given by 
	\begin{equation}
		F^{01}=e^{{-2}(v+\lambda)}\phi'(r)=e^{-(v+\lambda)} E(r),\label{eq15}
	\end{equation}
	for the electrostatic field intensity in the form
	\begin{equation}
		E(r)= e^{-(v+\lambda)}\hspace{1mm}\phi'(r).\label{eq16}
	\end{equation}
	The matter content is described by the charged perfect fluid energy momentum tensor, as given in equation (\ref{eq7}).

	%The static spherically symmetric metric (\ref{eq12}), the electromagnetic potential (\ref{eq14}) and the matter distribution (\ref{eq7}) result in the charged EGB field equations. These are expressed by the following equations:
We derive the charged  EGB field equations for a static spherically symmetric manifold in $N$ dimensions as follows
	{\allowdisplaybreaks
		\begin{subequations}\label{eq20}
			\begin{eqnarray}
				\kappa_N\biggl(\rho+\frac{E^2}{2\mathscr{A}_{N-2}}\biggr)&=&(N-2)\biggl[\frac{(N-3)(1-Z)-2x \dot{Z}}{2x}\nonumber\\
				&&\mbox{}+\frac{\alpha(N-3)(N-4)(1-Z)}{2x^2}\biggl(-4x\dot{Z}+(N-5)(1-Z)\biggr)\biggr],\nonumber
				\\%\label{eq22}
				\label{oldrho} \\
				\kappa_N\biggr(p-\frac{E^2}{2\mathscr{A}_{N-2}}\biggr)&=&(N-2)\biggl[\frac{2Z\dot{y}}{y}+\frac{(N-3)(Z-1)}{2x}\nonumber\\
				&&\mbox{}+\alpha(N-3)(N-4)(1-Z)\biggl(\frac{4Z\dot{y}}{xy}-\frac{(N-5)(1-Z)}{2x^2}\biggr)\biggr],\label{eq303}
				%\label{eq23}\\
				\\
				%\label{eq303}
				\kappa_N\biggl(p+\frac{E^2}{2\mathscr{A}_{N-2}}\biggr)&=&\frac{2}{y}(2xZ\ddot{y}+x\dot{Z}\dot{y}+(N-2)\dot{y}Z)\nonumber\\
				&&\mbox{}+(N-3)\biggl(\dot{Z}+\frac{(N-4)(Z-1)}{2x}\biggr) \nonumber \\
				&&\mbox{}+\alpha(N-3)(N-4)\biggl(\frac{4\dot{Z}\dot{y}(1-3 z)}{y}+\frac{8 Z(1-Z)\ddot{y}}{y}\nonumber\\
				&&\mbox{}+\frac{4(N-4) Z (1-Z)\dot{y}}{xy}+\frac{2(N-5) \dot{Z}(1-Z)}{x}\nonumber\\
				&&\mbox{}-\frac{(N-5)(N-5)(1-Z)^2}{2x^2}\biggr),%\label{eq24}
				\\\nonumber
				\\
				\sigma^2&=&\frac{Z\biggl(2x^\frac{(N-1)}{2}\dot{E}+(N-2) x^\frac{(N-3)}{2} E\biggr)^2}{(\mathscr{A}_{N-2})^2 x^{(N-2)}},\label{eqSigma}%\label{eq25}
			\end{eqnarray}
	\end{subequations}}
where the dots represent differentiation with respect $x$.  The resulting system describes the dynamics of charged gravitating EGB spheres in higher dimensions. When $\alpha=0$, we reduce to $N$ dimensional general relativity. The EGB equations were first derived by Naicker {\it et al} \cite{NMB 2023} and we have verified that they are correct.
	
To simplify system (\ref{eq20}), we assume isotropic pressures, which is typically the common assumption made when studying realistic perfect fluids in general relativity. Eliminating $p$ from  (\ref{eq20}b) and (\ref{eq20}c), we obtain the charged  condition of  pressure isotropy given by 
	\begin{eqnarray}
		&&\biggl[2x^3\dot{y}+4\hat{\alpha} x^2 \dot{y}+(N-3) x^2 y+2\hat{\alpha}(N-5) xy-2\hat{\alpha}\left((N-5) y-6 x \dot{y}\right) Z\biggr] \dot{Z}\nonumber \\\nonumber
		&&\mbox{} +2\hat{\alpha}\biggl[-4x^2 \ddot{y}+4x\dot{y}+(N-5) y \biggr] Z^2
		+\biggl[4x^3 \ddot{y}+8\hat{\alpha} x^2\ddot{y}-8\hat{\alpha} x \dot{y}-(N-3) xy -4\hat{\alpha}y \biggr]Z\\ 
		&&\mbox{} +\biggl[(N-3)x+2\hat{\alpha}(N-5)-\frac{N-2}{N-3} x^2 E^2 \biggr] y=0, \label{eq27}
	\end{eqnarray}
	where we have set
	\begin{eqnarray}
		\hat{\alpha}=\alpha(N-3)(N-4).\label{eq28}
	\end{eqnarray}
 We can write equation (\ref{eq27}) either as a second order linear differential equation in $y$ or as a first order nonlinear ordinary differential equation in $Z$. In this study, we have taken the latter approach. Equation (\ref{eq27}) is regarded as an Abel equation of the second kind in $Z$ if $y$ and $E$ are specified.  Finding solutions to this equation is essential for determining an understanding of the gravitational behaviour  of the model.  Abel differential equations are generally challenging to solve, with no known general solutions. However, in certain cases they can be simplified, yielding particular new exact solutions. We consider such an approach here.

Using a transformation by Polyanin and Zaitsev \cite{PZ2018}, we introduce a new dependent variable 
		\begin{eqnarray}
		u&=&\Biggl[Z-\frac{\biggl((N-3)x+2\hat{\alpha}(N-5)\biggr) y-2x\left(x+2\hat{\alpha}\right) \dot{y}}{2\hat{\alpha}(6x\dot{y}+(N-5) y)}\Biggr] U,\label{eq29}
	\end{eqnarray}
	where $u$ is a function of $x$, and $U$ is given by
	\begin{eqnarray}
		U=\exp \biggl(-\int \frac{(4x\dot{y}-4x^2\ddot{y}+(N-5) y)}{x(6x\dot{y}+(N-5) y)} dx\biggr).\label{eq30}
	\end{eqnarray}
Note: $N\geq5$, $\alpha\neq0$ and $6x\dot{y}+\left(N-5\right)y\neq0$. This transformed equation has been used by Naicker {\it et al} \cite{NMB 2023} for the first time in a model for an EGB charged sphere. 	
Thus, the Abel differential equation (\ref{eq27}) reduces to the canonical differential equation of the form
	\begin{equation}
		u\dot{u}=F_0+F_1 u,
		\label{eq31}
	\end{equation}
	where the new functions $F_0$ and $F_1$ are given by 
	\begin{eqnarray}
		F_0&=&x^2(-2y+4(x+2\hat{\alpha})\dot{y})\biggl((N-3)y(\dot{y}+2(x+2\alpha(N-4)(N-5))\ddot{y})\nonumber\\
		&&\mbox{}+2\dot{y}\biggl((x-4\hat{\alpha})\dot{y}+2x(x+2\hat{\alpha})\ddot{y}\biggr)\biggr)\nonumber\\
		&&\mbox{}\times \frac{U^2}{2\hat{\alpha}^2\bigl(6x \dot{y}+(N-5) y\bigr)^3}-\frac{(N-2) xy E^2 U^2}{2\hat{\alpha} (N-3)\bigl(6x \dot{y}+(N-5) y\bigr)},
		\label{eq32}
	\end{eqnarray}
	{and}
	\begin{eqnarray}
		F_1&=&\frac{x\bigl(y-2(x+2\hat{\alpha})\dot{y})}{\hat{\alpha}\bigl(6x\dot{y}+(N-5) y)^2}
		\biggl((N-3)\dot{y}-2x\ddot{y}\biggr) U. \label{eq33}
	\end{eqnarray}
To solve the condition of pressure isotropy, we need to solve the reduced equation (\ref{eq31}). Since $F_0$ and $F_1$ depend on $y$, its derivative and $E^2$, progress can only be made by selecting suitable forms for $y$ and $E^2$.

	\section{A New Explicit  Solution} \label{explicit}
%Earlier solutions to equation (\ref{eq27}), including those of Manyathi et al (2026) and Naicker et al (2023b), were obtained by choosing
For the Polynanin and Zaitsev \cite{PZ2018} transformation to be meaningful and to lead to closed form solutions, we need to complete the integration in (\ref{eq30}) explicitly. A known solution to  (\ref{eq27}) for $E=0$ can be obtained via  $y=\sqrt{x}$, first found by Hansraj and Mkhize \cite{HM2020} for the spacetime dimension $N=6$.   When $E\neq0$, a solution to (\ref{eq27}) via  $y=\sqrt{x}$ for general $N$ was provided by Naicker {\it et al} \cite{NMB 2023}. We also find that a family of exact solutions arise for the functional form
	\begin{eqnarray}
		y=x^m\label{eq58},
	\end{eqnarray}
		where $m$ is some real number. Using (\ref{eq58}), (\ref{eq29}) becomes
	\begin{eqnarray}
	u=\biggl(Z-\frac{x(2m+N-3)+2\hat{\alpha}(2m+N-5)}{2\hat{\alpha}(6m+N-5)}\biggr) U,\label{eq59}
\end{eqnarray}
		where $U$ now has the form
	\begin{eqnarray}
		U=x^{\frac{4m^2-8m-N+5}{6m+N-5}}\label{eq60}.
	\end{eqnarray}
	It is remarkable to note that when (\ref{eq58}) holds, (\ref{eq30}) can be evaluated explicitly. Then equation (\ref{eq31}) becomes
	\begin{eqnarray}
		u\dot{u}=G_0\hspace{1mm}E^2+G_1u+G_2 \label{eq61},
	\end{eqnarray}
where the new functions $G_0$, $G_1$, $G_2$ are expressed as follows 
	\begin{subequations}
		\begin{eqnarray}
			G_0&=&-\frac{(N-2)x^\frac{8m^2-10m-N+5}{6m+N-5}}{2\hat{\alpha}(N-3)(6m+N-5)},\label{62}\\
			\nonumber\\
			G_1&=&\frac{m(2m-N+1)x^{{\frac{4m^2-14m-2N+10}{6m+N-5}}}}{\hat{\alpha}(6m+N-5)^2}			\biggl((2m-1)x+4\hat{\alpha} m\biggr),\label{eq63}\\
			\nonumber\\
			G_2&=&\frac{m x^\frac{8m^2-22m-3N+15}{6m+N-5}\left((2m-1) x+4\hat{\alpha} m\right)}{\hat{\alpha}^2(6m+N-5)^3}
			\biggl((2m-1)(2m+N-3)x\nonumber\\ &&\mbox{}+4\hat{\alpha}(2m^2-9m+mN-N+5)\biggr),\label{eq64}
		\end{eqnarray}
	\end{subequations}
which reduces to known models when $m=\frac12$.

In order to solve equation (\ref{eq61}), we need to express it in variable separable form. To achieve this, we introduce 
 a new transformation 
	\begin{eqnarray}
		u=\mathscr{Q} \beta,\label{eq133}
	\end{eqnarray}
	where $ \mathscr{Q}$ and $\beta$ are functions of $x$. We take $\mathscr{Q}$ to be the new dependent variable and consider restrictions on $\beta$ to ensure separability. Invoking (\ref{eq133}), equation (\ref{eq61}) becomes
%\begin{eqnarray}
		%\beta \mathscr{Q}(\dot{\beta} \mathscr{Q}+\beta \dot{\mathscr{Q}})=G_0 E^2+G_1 \beta \mathscr{Q}+ G_2.\label{eq71}
	%\end{eqnarray}
	\begin{eqnarray}
		\mathscr{Q} \dot{\mathscr{Q}}=\frac{1}{\beta}(G_1 \mathscr{Q} -\dot{\beta}\mathscr{Q}^2)+\frac{G_0}{\beta^2} E^2+\frac{G_2}{\beta^2}.\label{eq71}
	\end{eqnarray}
	%We note that placing restriction on $\dot{\beta}$ yields new classes of solutions. The presence of charge provides greater freedom. We consider these cases below: 
%\section{Case 1: $\dot{\beta}\neq 0$}
%When $\dot{\beta}\neq0$, we have equation \ref{eq71} to solve. 
For this equation to be  of  variable separable form, the right hand side must  be a product of a function of $x$ and a function of $\mathscr{Q}$.  We first set 
	\begin{eqnarray}
		G_1=k \dot{\beta},\label{eq73}
	\end{eqnarray}
	where $k$ is a constant. This implies that 
	\begin{eqnarray}
		\beta&=&\int\frac{G_1}{k}dx,\label{120}
	\end{eqnarray}
or
	\begin{eqnarray}
		\beta&=& \frac{(2m-N+1) x^\frac{4m^2-8m-N+5}{6m+N-5} }{2\hat{\alpha}k(4m^2-8m-N+5)(6m+N-5)}
		\biggl((4m^2-8m-N+5) x+8\hat{\alpha}m^2 \biggr)+\beta_0, \nonumber\\
		\label{eq131}
	\end{eqnarray}
	where $\beta_0$ is a constant of integration, and we have used (\ref{eq63}). Then equation (\ref{eq71}) becomes 
	\begin{eqnarray}
		\mathscr{Q}\dot{\mathscr{Q}}=\frac{\dot{\beta}}{\beta} (k \mathscr{Q}-\mathscr{Q}^2) +\frac{G_0}{\beta^2} E^2+\frac{G_2}{\beta^2}.\label{eq75}
	\end{eqnarray} 
To make further progress, we need to choose the specific form of the electromagnetic field 
\begin{eqnarray}
		E^2 &= &-\frac{G_2}{G_0},\label{eqnE}
	\end{eqnarray}
	or	
	\begin{eqnarray}
	E^2&=&\frac{1}{\hat{\alpha}(N-2)(6m+N-5)^2 x^2} 
	\biggl[2m(N-3) \biggl((-2m+1)^2(2m+N-3) x^2 \nonumber\\
	&&\mbox{}+4\hat{\alpha}(-2m+1)^2(2m+N-5) x+16 \hat{\alpha}^2 m (2m^2-9m+mN-N+5)\biggr)\biggr].\label{eq86}
	\end{eqnarray}
	Note that this is equivalent to setting (\ref{eqnE}) in equation (\ref{eq61}). Given this observation, we revert to  (\ref{eq61}) in order to make the analysis more transparent. Invoking (\ref{eqnE}) in equation (\ref{eq61}), we have
	\begin{eqnarray}
\dot{u}=G_1,
\end{eqnarray}
which can be integrated directly to yield
\begin{eqnarray}
u=  \frac{(2m-N+1) x^{\frac{4m^2-8m-N+5}{6m+N-5}} \biggl((4m^2-8m-N+5) x +8\hat{\alpha} m^2\biggr)}{2\hat{\alpha} (4m^2-8m-N+5)(6m+N-5)}+C,
\end{eqnarray}
where $C$ is a constant of integration.
	Inverting equation (\ref{eq59}), we have the form of $Z$ as 
\begin{eqnarray}
Z&=&\frac{1}{\hat{\alpha}(6m+N-5)(-4m^2+8m+N-5)}\nonumber\\
&&\mbox{}\times \biggl[ -(2m-1)(4m^2-8m-N+5)x+\nonumber\\
&&\mbox{}\biggl(\hat{\alpha}-C\hat{\alpha}(6m+N-5)(4m^2-8m-N+5)x^{\frac{-4m^2+8m+N-5}{6m+N-5}}\biggr)\nonumber\\
&&\mbox{}\biggl(-16m^3+32m^2+10m(N-5)+(N-5)^2\biggr)\biggr].\label{eq91}
\end{eqnarray}
	Here, the gravitational potential $Z$ is given explicitly for all spacetime dimensions $N\geq5$. As a result, the charged condition of pressure isotropy  admits exact solutions for $Z$ in (\ref{eq91}), with $y$ given by (\ref{eq58}), and $E^2$ given by (\ref{eq86}). { Therefore, we have found a new family of explicit solutions to the charged EGB equations with the gravitational potential $Z$ specified by (\ref{eq91})}.

We summarize our findings in this section in the following theorem:
\begin{thm}
{When $y=x^m$, the  charged isotropic pressure condition has the explicit solution for $Z$ given by (\ref{eq91}) with the electromagnetic field  (\ref{eq86})}.
\end{thm}

\begin{figure}[t] 
\centering 
\includegraphics[width=1\textwidth]{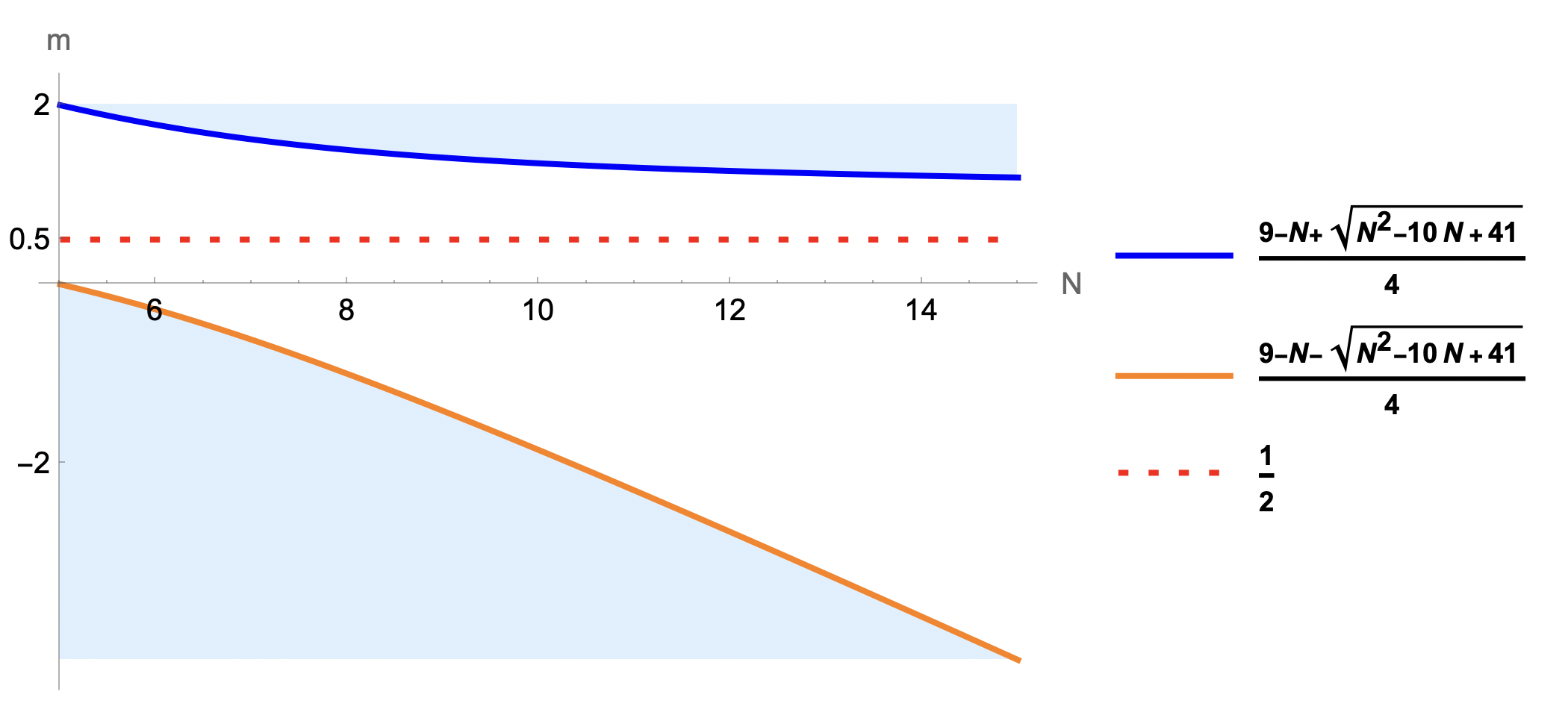} 
\caption{Plot of $\frac{9-N+\sqrt{N^2-10N+41}}{4}$, $\frac{9-N-\sqrt{N^2-10N+41}}{4}$. The dotted line indicates the disallowed value $m=\frac{1}{2}$.} 
\label{figure 1:Plot 1} 
\end{figure}

The choice of the electric field $E^2$ in (\ref{eq86}) is specific and does restrict the range of $m$. For example, when $m=\frac12$, corresponding to the Naicker {\it et al} \cite{NMB 2023} result, we have $E^2 = -\frac{4\hat{\alpha}(N-3)}{(N-2)^2 x^2}<0$ which is not viable. Consequently the range of $m$ must be restricted. On  examining the expression of the electromagnetic field (\ref{eq86}),  we have the following conditions on $m$:
\begin{itemize}
\item {For  $m>0$, if $m>\frac{9-N+\sqrt{N^2-10N+41}}{4}$, $E^2$ is always positive for  $N\geq5$.}
\item {For  $m<0$, if $m<\frac{9-N-\sqrt{N^2-10N+41}}{4}$, $E^2$ is always positive for $N\geq5$.}
\end{itemize}
The regions of permitted values for $m$ are represented by the shaded regions in Fig. \ref{figure 1:Plot 1}. We see that $m=\frac12$, represented by the dotted red line, is in the restricted zone. For $m=\frac12$ we need to make the choice of Naicker {\it et al} \cite{NMB 2023} for $E^2$ which leads to implicit solutions. Consequently there exist charged exact solutions of the form $y=x^m,m\neq\frac12$, which are distinct from the result  in \cite{NMB 2023}.
As  visually illustrated in  Fig.  \ref{figure 1:Plot 1}, the electric field remains positive in the shaded $m$ regions. 

\section{Other Exact solutions } \label{exact}
\begin{figure}[t] 
\centering 
\includegraphics[width=1\textwidth]{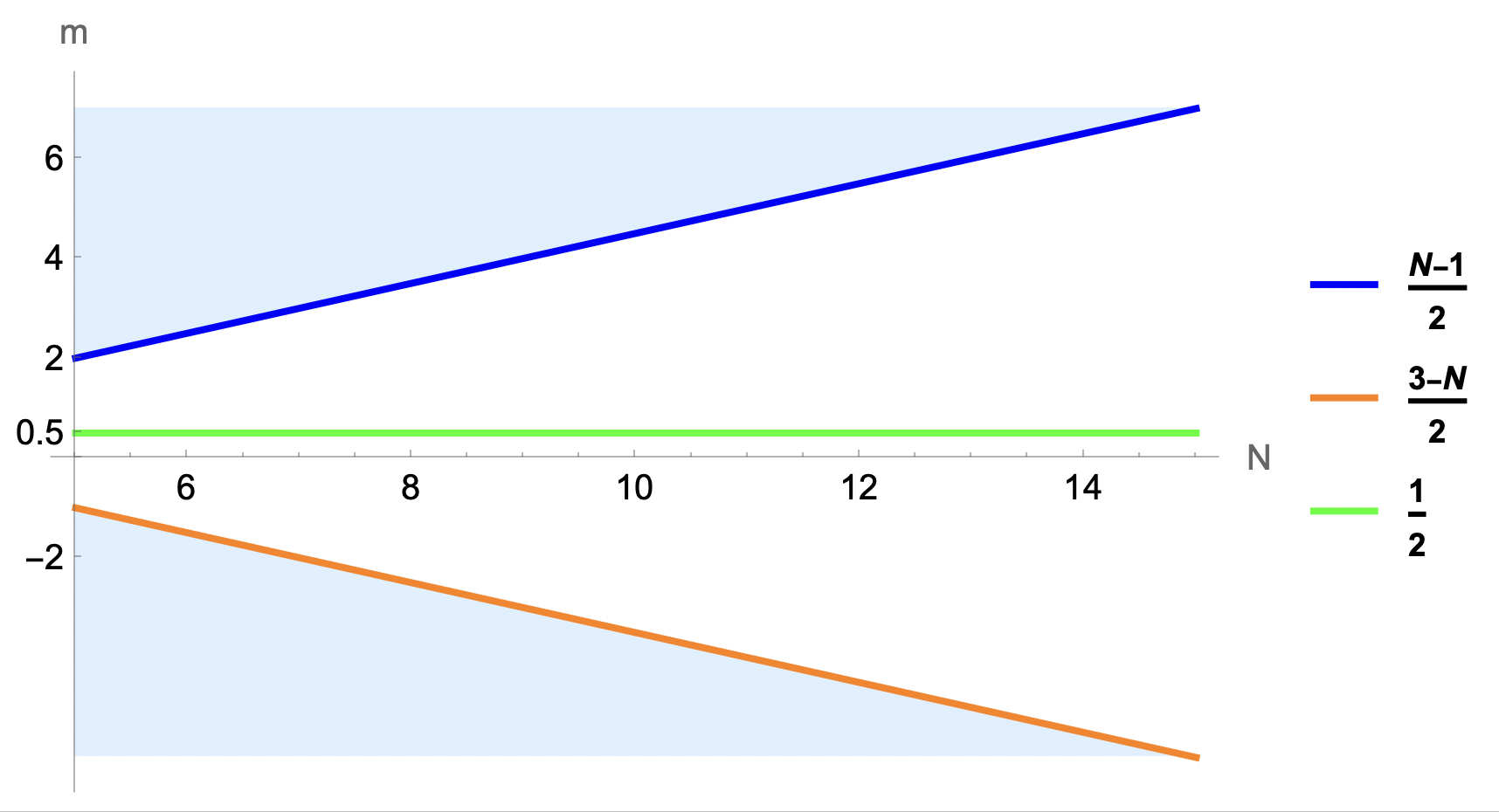} 
\caption{Plot of $\frac{9-N+\sqrt{N^2-10N+41}}{4}$ and $\frac{2-\sqrt{N-2}}{2}$. The dotted line indicates the special value of $m=\frac{1}{2}$. } 
\label{figure 2: Plot 2} 
\end{figure}

We observe that equation (\ref{eq75}) can also be expressed in variable separable form for a different choice of $E^2$. 
In this case, we  require $\frac{G_0}{\beta^2} E^2+\frac{G_2}{\beta^2}$ in equation (\ref{eq75}) to be proportional to $\frac{\dot{\beta}}{\beta}$. This gives 
\begin{eqnarray}
\frac{G_0}{\beta^2} E^2+\frac{G_2}{\beta^2}=\frac{l \dot{\beta}}{\beta},
\end{eqnarray}
where $l$ is some arbitrary constant. This forces the electromagnetic field to take the form
\begin{eqnarray}
E^2&=& \frac{\beta^2}{G_0}\left(\frac{l \dot{\beta}}{\beta}-\frac{G_2}{\beta^2}\right).\label{eq113}
\end{eqnarray}
Then using the expression (\ref{eq131}) for $\beta$, the specific form of the electromagnetic field becomes
\begin{eqnarray}
E^2=E_{-2}x^{-2}+E_{-1}x^{-1}+E_{0} x^0+E_1 x^{\frac{-4m^2-4m-N+5}{6m+N-5}}+E_2 x^{\frac{-4m^2+2m}{6m+N-5}},\label{eq92}
\end{eqnarray}
where 
\begin{subequations}
\begin{eqnarray}
E_{-2}&=&32\hat{\alpha}^2 m^2\biggl(-lm^2(-2m+N-1)^2+k^2(4m^2-8m-N+5)\nonumber\\
&&\mbox{}\times (2m^2-9m+mN-N+5)\biggr),\\
E_{-1}&=&4\hat{\alpha} m\biggl(m\left(4m^2-8m-N+5\right)\left(2k^2(2m-1)(2m+N-3)-l(-2m+N-1)^2\right)\nonumber\\
&&\mbox{}+2(2m-1)\biggr(k^2(4m^2-8m-N+5)(2m^2-9m+mN-N+5)\nonumber\\
&&\mbox{}-lm^2(-2m+N-1)^2\biggr)\biggr),
\\
E_0&=& m(2m-1)(4m^2-8m-N+5)(2k^2(2m-1)(2m+N-3)-l(-2m+N-1)^2), \nonumber\\ \\
E_1&=&8\hat{\alpha}^2 \beta_0 k l m^2(-2m+N-1)(6m+N-5)(-4m^2+8m+N-5),\\
E_2&=&2\hat{\alpha} \beta_0 k l m(2m-1)(-2m+N-1)(6m+N-5)(-4m^2+8m+N-5).
\end{eqnarray}
\end{subequations}
As before, the choice (\ref{eq92}) for $E^2$ restricts the range of $m$. 
Upon examining the expression of the electromagnetic field (\ref{eq92}),  we have the following conditions on $m$:
\begin{itemize}
\item
For  $m>0$, if $m\geq \frac{N-1}{2}$, $l>0$ and $\beta_0>0$, $E^2$ is always positive for   $N\geq5$.
\item For  $m<0$, if $m<\frac{3-N}{2}$, $l<0$ and $\beta_0<0$, $E^2$ is always positive for   $N\geq5$. When $m=\frac{3-N}{2}$, $E^2$ is always positive for   $N\geq5$ provided $l>0$, $k>0$ and $\beta_0<0$.
\item  When $m=\frac12$, $E^2$ is always positive for   $N\geq5$.
\end{itemize}
 The permitted values for $m$ are represented by shaded regions in Fig. \ref{figure 2: Plot 2}. Observe that the solid green line corresponds to $m=\frac12$, the Naicker {\it et al} \cite{NMB 2023} model, which is a special case of our more general result (\ref{eq92}). As  visually illustrated in  Fig. \ref{figure 2: Plot 2}, the electromagnetic field remains positive in the shaded $m$ regions. Consequently another class of exact solutions are obtainable corresponding to $y=x^m$.
 
It remains to obtain the function $\mathscr{Q}$ (or equivalently $Z$) satisfying (\ref{eq75}). Substituting (\ref{eq113}) into equation (\ref{eq75}) we obtain 
	\begin{eqnarray}
		\frac{\mathscr{Q}\dot{\mathscr{Q}}}{k\mathscr{Q}-\mathscr{Q}^2+l}=\frac{\dot{\beta}}{\beta} ,\label{eq76}
	\end{eqnarray}
	which is a separable differential equation. 
	
Note that from (\ref{eq76}), two cases arises when $l \neq-\frac{k^2}{4}$ and when $l=-\frac{k^2}{4}$. We consider each case separately.
\subsection{Case 1: $l\neq -\frac{k^2}{4}$}
Integrating (\ref{eq76}) we find 
	\begin{eqnarray}
		\frac{k \arctan\left(\frac{k-2 \mathscr{Q}}{\sqrt{-k^2-4 l}}\right)}{\sqrt{-k^2-4 l}}-\frac{1}{2}\log(\mathscr{Q}^2-k \mathscr{Q}-1)= \log{\beta}+c_1,\label{eq78}
		%\log{\frac{1}{k}} &&\nonumber\\
		%\mbox{}\times \biggl[\frac{(2m+1-N) x^\frac{8m+5+4m^2-N}{-5+6m+N} }{2\alpha(-8m+5+4m^2-N)(N-4)(N-3)(-5+6m+N)} +\beta_0 \biggr] +c_1,&&\nonumber\\
		%\label{eq78}
	\end{eqnarray}
	where $c_1$ is a constant of integration.
	We can replace the function $\mathscr{Q} $ with $u$ from (\ref{eq133}), and $\beta$ from (\ref{eq131}). Hence (\ref{eq78}), after a lengthy calculation, can be written as  
	\begin{eqnarray}
		&&\frac{k}{\sqrt{-k^2-4 l}}
		\Biggl[\arctan\biggl(k-2\biggl(u\biggl(\frac{(2m-N+1) x^\frac{4m^2-8m-N+5}{6m+N-5} }{2\hat{\alpha}k(4m^2-8m-N+5)(6m+N-5)}\nonumber\\
		&&\mbox{}\biggl((4m^2-8m-N+5) x+8\hat{\alpha} m^2\biggr)+\beta_0 \biggr)^{-1} \biggr)
		\biggl(\sqrt{-k^2-4 l}\biggr)^{-1}\biggr)\Biggr]\nonumber\\
		&&\mbox{} -\frac{1}{2}\log\biggl[ \biggl( u\biggl(\biggl(\frac{(2m+1-N) x^\frac{4m^2-8m-N+5}{6m+N-5} }{2\hat{\alpha} k(4m^2-8m-N+5)(6m+N-5)}\biggl) \nonumber\\ 
		&&\mbox{}\times 
		\biggl((4m^2-8m-N+5) x+8\hat{\alpha} m^2 \biggr)+\beta_0 \biggr)^{-1}\biggr)^2
		\nonumber\\
		&&\mbox{}-k \biggl( u\biggl(\biggl(\frac{(2m-N+1) x^\frac{4m^2-8m-N+5}{6m+N-5} }{2\hat{\alpha} k(4m^2-8m-N+5)(6m+N-5)}\biggr)\nonumber\\
		&&\mbox{}\times \biggl((4m^2-8m-N+5) x+8\hat{\alpha} m^2\biggr)% 
		+\beta_0 \biggr)^{-1}\biggr)-1\biggr]
		\nonumber\\ &=&\log\biggl[\frac{(2m-N+1) x^\frac{4m^2-8m-N+5}{6m+N-5} }{2\hat{\alpha} k(4m^2-8m-N+5)(6m+N-5)}
		\biggl((4m^2-8m-N+5) x+8\hat{\alpha} m^2 \biggr)%\nonumber\\
		+\beta_0\biggr]+c_1, \nonumber\\
	\end{eqnarray}
	which contains the variable $u$.
	Finally, we invoke (\ref{eq59}) and write down the solution of (\ref{eq27}) in terms of $Z$ as follows
	\begin{eqnarray}
		&&\frac{k}{\sqrt{-k^2-4 l}}\nonumber\\
		&&\mbox{}\Biggl[\arctan\biggl(k-2\biggl((G_3+Z) x^{-\frac{-4m^2+8m+N-5}{6m+N-5}}\nonumber\\
		&&\mbox{}\biggl[\frac{(2m-N+1) x^\frac{4m^2-8m-N+5}{6m+N-5} }{2\hat{\alpha} k(-4m^2-8m-N+5)(6m+N-5)}\nonumber\\
		&&\mbox{}\biggl((4m^2-8m-N+5) x+8\hat{\alpha}m^2 \biggr)+\beta_0 \biggr]^{-1} \biggr)\nonumber\\
		&&\mbox{} \biggl(\sqrt{-k^2-4 l}\biggr)^{-1}\biggr)\Biggr]
		-\frac{1}{2}\log\biggl[ \biggl( (G_3+Z) x^{-\frac{-4m^2+8m+N-5}{6m+N-5}}\nonumber\\
		&&\mbox{}\biggl[\frac{(2m+1-N) x^\frac{4m^2-8m-N+5}{6m+N-5} }{2\hat{\alpha} k(4m^2-8m-N+5)(6m+N-5)}\nonumber\\
		&&\mbox{}\biggl((4m^2-8m-N+5) x+8\hat{\alpha}m^2 \biggr)+\beta_0 \biggr]^{-1}\biggr)^2\nonumber\\
		&&\mbox{}-k \biggl( (G_3+Z) x^{-\frac{-4m^2+8m+N-5}{6m+N-5}}\nonumber\\
		&&\mbox{}\biggl[\frac{(2m-N+1) x^\frac{4m^2-8m-N+5}{6m+N-5} }{2\hat{\alpha} k(4m^2-8m-N+5)(6m+N-5)}\nonumber\\
		&&\mbox{}\biggl((4m^2-8m-N+5) x+8\hat{\alpha} m^2 \biggr)+\beta_0 \biggr]^{-1}\biggr)-1\biggr]\nonumber\\
		&=&\log\biggl[\frac{(2m-N+1) x^\frac{4m^2-8m-N+5}{6m+N-5} }{2\hat{\alpha} k(4m^2-8m-N+5)(6m+N-5)}\nonumber\\
		&&\mbox{}\biggl((4m^2-8m-N+5) x+8\hat{\alpha} m^2 \biggr)+\beta_0\biggr]+c_1, \label{eq82}
	\end{eqnarray}
	where we  have defined 
	\begin{eqnarray}
		G_3=\biggl(-\frac{x(N-3)+2\hat{\alpha}(N-5)-2m(x+2\hat{\alpha})}{2\hat{\alpha}(-5+6m+N)}\biggr),\label{eqG3}
	\end{eqnarray}
to simplify the form of the solution. Clearly this is an implicit solution for the potential $Z$.

Observe that, when $m=\frac{1}{2}$,  (\ref{eq92}) becomes 
\begin{eqnarray}
E^2=\frac{(N-3)\biggl( l (N-2) x\left(2\hat{\alpha}\beta_0 k-1\right)-2\hat{\alpha}(2k^2-l)\biggr)}{k^2(N-2)^2 x^2}.
\end{eqnarray}
If we set the constants 
\begin{eqnarray}
\beta_0&=&\frac{1}{2\hat{\alpha} k },\qquad\qquad 
l=k^2\left(2+\frac{A}{\alpha}\right),
%A&=&-\frac{(l-2k^2)}{k^2}.
\end{eqnarray}
%\begin{eqnarray}
%\frac{l-2k^2}{k^2}=A
%\end{eqnarray}
%\begin{eqnarray}
%k&=&1,\nonumber\\
%l&=&0,\nonumber\\
%\alpha&=&-\frac{1}{2} A.
%\end{eqnarray}
then we obtain 
\begin{eqnarray}
	E^2=\frac{2A\hspace{1mm}(N-3)^2(N-4)}{(N-2)^2 x^2}.
\end{eqnarray}
This is the exact form obtained by Naicker {\it at al} \cite{NMB 2023}. This emphasises the consistency of our result.

{We have therefore obtained a new exact class of EGB solutions to the charged condition of pressure isotropy for the potential $y=x^m$.} The electromagnetic field is given in the terms of power law functions in (\ref{eq92}). We note that (\ref{eq82}) is an implicit solution of the condition of pressure isotropy. This is in the same vein as the Naicker {\it et al} \cite{NMB 2023} solution. However, we note that our forms of $y$ and $E$ allow for a wider class of solutions. Thus, we have generalised the Naicker {\it et al} \cite{ NMB 2023} result and obtained a new family of  solutions for charged gravitating spheres valid for $N\geq5$. We can summarise our result as: 
\begin{thm}
When $y=x^m$, the charged condition of pressure isotropy has the implicit solution for $Z$ given by (\ref{eq82}) with the electromagnetic field (\ref{eq92}) and $l\neq-\frac{k^2}{4}$.
\end{thm}

	\subsection{Case 2: $l=-\frac{k^2}{4}$}
	Note that if we set $l=-\frac{k^2}{4}$ in equation (\ref{eq76}), the separable equation can be written as
	\begin{eqnarray} 
	\frac{\mathscr{Q}\dot{\mathscr{Q}}}{k \mathscr{Q}-\mathscr{Q}^2-\frac{k^2}{4}}=\frac{\dot{\beta}}{\beta},
	\end{eqnarray}
	Integrating the above equation yields
	\begin{eqnarray}
	-\frac{k}{k-2\mathscr{Q}}-\log(k-2 \mathscr{Q})= \log(\beta)+\mathscr{Q}_0,
	\end{eqnarray}
	where $\mathscr{Q}_0$ is a constant of integration. The above expression can be  written as 
	\begin{eqnarray}
	se^s=-\beta k \mathscr{Q}_0,\label{eqnB}
	\end{eqnarray}
	where $s$ is given by 
	\begin{eqnarray}
	s=-\frac{k}{k-2\mathscr{Q}}.
		\end{eqnarray}
	Equation (\ref{eqnB}) can be expressed in closed form as
	\begin{eqnarray}
	s= W(-\beta k \mathscr{Q}_1),
	\end{eqnarray}
	where $W$ is the Lambert $W$ function \cite{CGHJK1996} and $ \mathscr{Q}_1$ is a constant. Thus, solving for $\mathscr{Q}$, we obtain 
	%\begin{eqnarray}
	%d=-\frac{W(-\beta k \mathscr{Q})}{k},
	%\end{eqnarray}
%thus  $\mathscr{Q}$ is given by 
	\begin{eqnarray}
	\mathscr{Q}=\frac{1}{2}\biggl(\frac{k}{W(-\beta k \mathscr{Q}_1)}+k\biggr). \label{eqnBB}
	\end{eqnarray}
Substituting (\ref{eqnBB}) into (\ref{eq133}) and subsequently (\ref{eq59}), { we obtain another new family of explicit solutions to the charged EGB equations} 	
	\begin{eqnarray}
	Z&=& \frac{1}{2} x^\frac{-4m^2+8m+N+5}{6m+N-5}\biggl(\frac{(2m-N+1) x^\frac{4m^2-8m-N+5}{6m+N-5}}{2\hat{\alpha} k(4m^2-8m-N+5)(6m+N-5)}\nonumber\\
	&&\mbox{}\left((4m^2-8m-N+5) x+8\hat{\alpha}  m^2 +\beta_0 \right)\biggr)\nonumber\\
	&&\mbox{}\left(k+\frac{k}{W \biggl[-\frac{\mathscr{Q}_1 (2m-N+1)x^\frac{4m^2-8m-N+5}{6m+N-5} \left((4m^2-8m-N+5)x+8\hat{\alpha} m^2 \right)}{2\hat{\alpha} (4m^2-8m-N+5)(6m+N-5)}-\mathscr{Q}_1\beta_0 k\biggl]}\right)\nonumber\\
	&&\mbox{}-G_3,\label{eqEx}
	\end{eqnarray}
	where $G_3$ is given in (\ref{eqG3}). The electromagnetic field is given by 
	\begin{eqnarray}
	E^2&=&\frac{(N-3)}{4\hat{\alpha} (4m^2-8m-N+5)(6m+N-5)(N-2)}\nonumber\\
	&&\mbox{}\times \biggl[m(2m-1)(4m^2-8m-N+5) x 
	+32\hat{\alpha}^2 m^2(m-2)^2(6m+N-5) x^{-1}\nonumber\\
	&&\mbox +2\hat{\alpha}m k \beta_0(2m-1)(-2m+N-1)(-4m^2+8m+N-5) x^\frac{-4m^2+8m+N-5}{-6m+N-5}\nonumber\\&&\mbox{}+8\hat{\alpha}^2 m^2 k \beta_0 (-2m+N-1)(-4m^2+8m+N-5) x^\frac{-4m^2+2m}{6m+N-5}\biggr].\label{eqEE}
	\end{eqnarray}
Note that in the case $m>0$, $E^2$ above is positive for  $m>1+\frac{\sqrt{N-1}}{4}$, provided $\beta_0$ and $k$ are selected to ensure positivity. For $m<0$, $E^2$ likewise remains positive for $m<\frac{5-N}{6}$ under appropriate choices of these parameters.

We can state our result as:
\begin{thm}
{When $y=x^m$, the charged isotropic pressure condition has an implicit solution for $Z$ given by (\ref{eqEx}) with  the electromagnetic field  (\ref{eqEE}) and $l=-\frac{k^2}{4}$. This solution depends on a special function, namely the Lambert $W$ function.  }
\end{thm}

\section{Matching}
To obtain a complete description of a relativistic radiating star, the interior solution must be smoothly matched to an appropriate exterior solution at the boundary of the star. For general spacetimes, the matching conditions are given by the Israel-Darmois conditions
\begin{subequations}\label{eq200}
	\begin{eqnarray}
		(ds^{2}_{-})_{\Sigma}=(ds^2_{+})_{\Sigma},\\
		(K^{-}_{ab})_{\Sigma}=(K^{+}_{ab})_{\Sigma},
	\end{eqnarray}
\end{subequations}
across a comoving boundary surface $\Sigma$ for the line element $ds^2$ and the extrinsic curvature $\boldsymbol{K}$.  The matching conditions (\ref{eq200}) have been studied in higher spacetime dimensions $N$ in general relativity for a given matter distribution by Maharaj and Brassel \cite{MB2021}. Higher order curvature corrections affect the spacetime geometry and dynamics; they involve the extrinsic curvature and the divergence-free part of the Riemann tensor which influence  the junction conditions as established by Davis \cite{d03}. However, Brassel {\it et al} \cite{BMG2023} showed that if (\ref{eq200}) is satisfied then the generalised EGB junction conditions yield a consistent solution. Therefore it is appropriate to utilise the Israel-Darmois conditions in EGB gravity, and in fact in general Lovelock gravity.

We illustrate the matching for a particular solution that we have generated earlier. The interior spacetime in this paper is given  by the metric 
\begin{equation}
	ds^2=-y^2(x)dt^2+\frac{1}{4xZ(x)}dx^2+x d\Omega^2_{(N-2)}\label{eq12a},
\end{equation}
where $y(x)$ and $Z(x)$ have forms (\ref{eq58}) and (\ref{eq91}) respectively, and $x=r^2$. The field equations (\ref{oldrho}) and (\ref{eq303}) are then given by
\begin{subequations}
\begin{eqnarray}
				\kappa_N\biggl(\rho+\frac{E^2}{2\mathscr{A}_{N-2}}\biggr)&=&(N-2)\biggl[\frac{(N-3)(1-Z)-2x \dot{Z}}{2x}\nonumber\\
				&&\mbox{}+\frac{\alpha(N-3)(N-4)(1-Z)}{2x^2}\biggl(-4x\dot{Z}+(N-5)(1-Z)\biggr)\biggr],\nonumber
				\\ \label{eq-1}
				\\
\kappa_N\biggr(p-\frac{E^2}{2\mathscr{A}_{N-2}}\biggr)&=&(N-2)\biggl[\frac{2Z\dot{y}}{y}+\frac{(N-3)(Z-1)}{2x}\nonumber\\
			 	&&\mbox{}+\alpha(N-3)(N-4)(1-Z)\biggl(\frac{4Z\dot{y}}{xy}-\frac{(N-5)(1-Z)}{2x^2}\biggr)\biggr].\label{eq-2}
					\end{eqnarray}
	\end{subequations}
The exterior spacetime is described by the Boulware-Deser-Wiltshire metric \cite{BD1985,W1986} which generalises the Reissner-Nordstrom spacetime of general relativity. It has the form 
\begin{eqnarray}
	ds^2=-F(r)dt^2+\frac{1}{F(r)} dr^2+r^2d\Omega^2_{(N-2)},\label{eq302}
\end{eqnarray}
where
\begin{eqnarray}
	F(r)=1+\frac{r^2}{2\alpha(N-3)(N-4)}\Biggl(1-\sqrt{1+4\alpha(N-4) \left(\frac{2M}{r^{N-1}}-\frac{\kappa_{N} Q^2}{(N-2) \mathscr{A}_{N-2} r^{2N-4}}\right)}\hspace{2mm}\Biggr),\nonumber
	\\
\end{eqnarray}
in $N$ spacetime dimensions. The presence of the gravitational mass $M$, charge $Q$, and the Gauss-Bonnet coupling constant $\alpha$ is reflected in $F(r)$.

The first fundamental form  matches the metrics  (\ref{eq12a}) and (\ref{eq302}) at the boundary $r=\mathscr{R}$. 
These conditions generate the relations
\begin{eqnarray}
	y(\mathscr{R}^2)^2&=& 1+\frac{\mathscr{R}^2}{2\alpha(N-3)(N-4)}\Biggl(1-\sqrt{1+4\alpha(N-4) \left(\frac{2M}{\mathscr{R}^{N-1}}-\frac{\kappa_{N} Q^2}{(N-2) \mathscr{A}_{N-2} \mathscr{R}^{2N-4}}\right)}\hspace{2mm}\Biggr),\nonumber
	\\\label{eq305} \\ 
	Z(\mathscr{R}^2)&=&\frac{1}{4\mathscr{R}^2}\left[1+\left(\frac{\mathscr{R}^2}{2\alpha(N-3)(N-4)}\right) \right.
	\nonumber \\
	&& \mbox{}\times\left.\Biggl(1-\sqrt{1+4\alpha(N-4) \left(\frac{2M}{\mathscr{R}^{N-1}}-\frac{\kappa_{N} Q^2}{(N-2) \mathscr{A}_{N-2} \mathscr{R}^{2N-4}}\right)}\hspace{2mm}\Biggr)\right].\label{eq306}
\end{eqnarray}
The gravitational mass $M$ can be written in the transparent form 
\begin{equation}
M = M_{GR}+M_{GB},\label{eqm}
\end{equation}
where \begin{eqnarray}
	M_{GR}&=&\frac{(N-3)}{2}\biggl(\left(1-4\mathscr{R}^2 Z(\mathscr{R}^2)\right) \mathscr{R}^{(N-3)}+\frac{\kappa_N Q^2}{(N-3)(N-2) \mathscr{A}_{N-2} \mathscr{R}^{(N-3)}}\biggr),\end{eqnarray}
and 
\begin{eqnarray}
	M_{GB}=\frac{1}{2}\biggl(\alpha(N-3)^2(N-4)\left(1-4\mathscr{R}^2Z(\mathscr{R}^2)\right)^2\mathscr{R}^{(N-5)}\biggr).\label{eqMGB}
\end{eqnarray}
The masses $M_{GR}$ and $M_{GB}$ represent  the general relativity and  EGB masses respectively.
 The spacetime dimension $N$, the radius of the star $\mathscr{R}$, and the Gauss-Bonnet parameter $\alpha$ determine the Gauss-Bonnet mass $M_{GB}$. 
 The second fundamental form ensures the vanishing of the radial pressure  at the boundary  $r=\mathscr{R}$. Then (\ref{eq303}) gives the condition
\begin{eqnarray}
	&&(N-2)\biggl[\frac{2Z(\mathscr{R}^2) \dot{y}(\mathscr{R}^2)}{y(\mathscr{R}^2)}+\frac{(N-3)(Z(\mathscr{R}^2) -1)}{2\mathscr{R}^2}
	+\alpha(N-3)(N-4)(1-Z(\mathscr{R}^2))\nonumber\\
	&&\mbox{}\times\biggl(\frac{4Z(\mathscr{R}^2)\dot{y}(\mathscr{R}^2)}{\mathscr{R}^2 y(\mathscr{R}^2)}-\frac{(N-5)(1-Z(\mathscr{R}^2) )}{2\mathscr{R}^4}\biggr)\biggr]+\frac{\kappa_N E(\mathscr{R}^2)^2}{2\mathscr{A}_{N-2}}=0,\label{eq307}
	%\\\label{eq307}
\end{eqnarray}
which is a further constraint on the parameters.

We also require continuity of the electric field across the boundary  $\mathscr{R}$.
The proper charge density from (\ref{eqSigma}) can be evaluated at the boundary $r=\mathscr{R}$ as 
%\begin{eqnarray}
%\sigma=\frac{\sqrt{\epsilon_2}\biggl(\mathscr{R}^{(N-2)} E'(\mathscr{R}^2)+(N-2) \mathscr{R}^{(N-3)} E(\mathscr{R}^2)\biggr)}{\mathscr{A}_{N-2} \mathscr{R}^{(N-2)}}.
%\end{eqnarray}
\begin{eqnarray}
\sigma=\frac{\sqrt{Z(\mathscr{R}^2)} \biggl(\mathscr{R}^{N-2}E\biggr)'}{\mathscr{R}^{N-2} \mathscr{A}_{N-2}}. \label{sigmabound}
\end{eqnarray}
The total charge $Q$ within a radius $\mathscr{R}$  of the hypersphere is given by
\begin{eqnarray}
Q=\mathscr{R}^{N-2} E,\label{eqc}
\end{eqnarray}
as measured by an external observer at infinity.
%The total charge within a radius $r$ of the hypersphere of radius $\mathscr{R}$ from (\ref{eq304}) is given by 
%\begin{eqnarray}
%Q=\int_{0}^{\mathscr{R}}\biggl(r^{(N-2)} E'(r^2)+(N-2)r^{(N-3)} E(r^2)\biggr)dr.\label{eqc}
%\end{eqnarray}
From (\ref{eq86}), the electromagnetic  field at the boundary is given by
\begin{eqnarray}
	E(\mathscr{R}^2)&=&\frac{1}{\sqrt{\alpha(N-2)(N-4)(6m+N-5)^2 \mathscr{R}^{4}} }
	\biggl[2m \biggl((-2m+1)^2(2m+N-3) \mathscr{R}^{4} \nonumber\\
	&&\mbox{}+4\alpha (N-3)(N-4)(-2m+1)^2(2m+N-5) \mathscr{R}^{2}\nonumber\\
	&&\mbox{}+16 \alpha^2 m (N-4)^2(N-3)^2(2m^2-9m+mN-N+5)\biggr)\biggr]^{\frac{1}{2}}.\label{eq09}
	\end{eqnarray}
The charge in equation (\ref{eqc}) can then be evaluated generating the expression
\begin{eqnarray}
	Q&=&\frac{ \mathscr{R}^{N-2}}{\sqrt{\alpha(N-2)(N-4)(6m+N-5)^2 \mathscr{R}^{4}} }
	\biggl[2m \biggl((-2m+1)^2(2m+N-3) \mathscr{R}^{4} \nonumber\\
	&&\mbox{}+4\alpha (N-3)(N-4)(-2m+1)^2(2m+N-5) \mathscr{R}^{2}\nonumber\\
	&&\mbox{}+16 \alpha^2 m (N-4)^2(N-3)^2(2m^2-9m+mN-N+5)\biggr)\biggr]^{\frac{1}{2}}.\label{eq309}
	\end{eqnarray}
 At the boundary $\mathscr{R}$, we  have expressions for the gravitational mass $M$, (\ref{eqm}), the proper charge density $\sigma$, (\ref{sigmabound}), the total charge $Q$, (\ref{eqc}), and the electric field $E$, (\ref{eq09}). These four quantities are all expressed in terms of the Gauss-Bonnet coupling constant $\alpha $, the spacetime dimension $N$, the boundary $\mathscr{R}$, and the free parameters $m$ and $C$.  These five parameters are then constrained via the equations (\ref{eq305}), (\ref{eq306}) and (\ref{eq307}). We can take  the observable quantities $\mathscr{R}$ and $\alpha $ to be fixed via (\ref{eq305}) and (\ref{eq306}). We note that the boundary of the star can be easily observed, while the Gauss-Bonnet coupling constant can be determined by measuring the observed deviation from general relativity of a range of physical quantities  including luminosity and gravitational mass.  Then the parameter $C$ can be constrained via  (\ref{eq307}). We are  finally left with the spacetime dimension $N$ and the free parameter $m$ which are related as indicated in \S \ref{exact}. As a result, the matching allows us freedom in choosing the spacetime dimension.

\begin{figure}[t] 
\centering 
\includegraphics[width=1\textwidth]{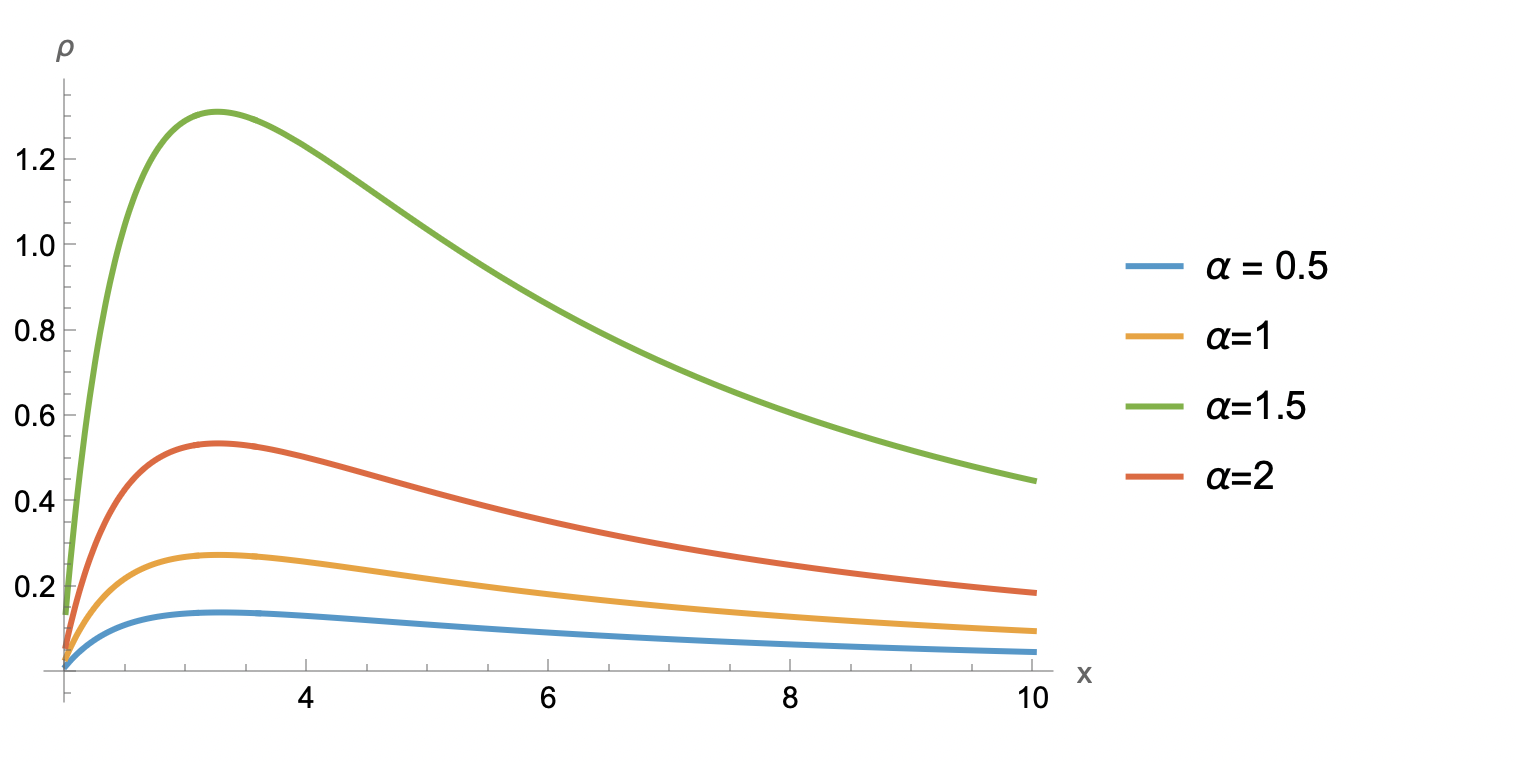} 
\caption{Plot of the energy density  $\rho$, (\ref{eq-1}),  against $x=r^2$, with the gravitational potential $Z$ and electromagnetic field $E^2$  given by (\ref{eq91}) and (\ref{eq86}) respectively. The parameters are taken to be $m=3$, $N=10$, and $C=1$.} 
\label{figure 5: Density} 
\end{figure}

\begin{figure}[t] 
\centering 
\includegraphics[width=1\textwidth]{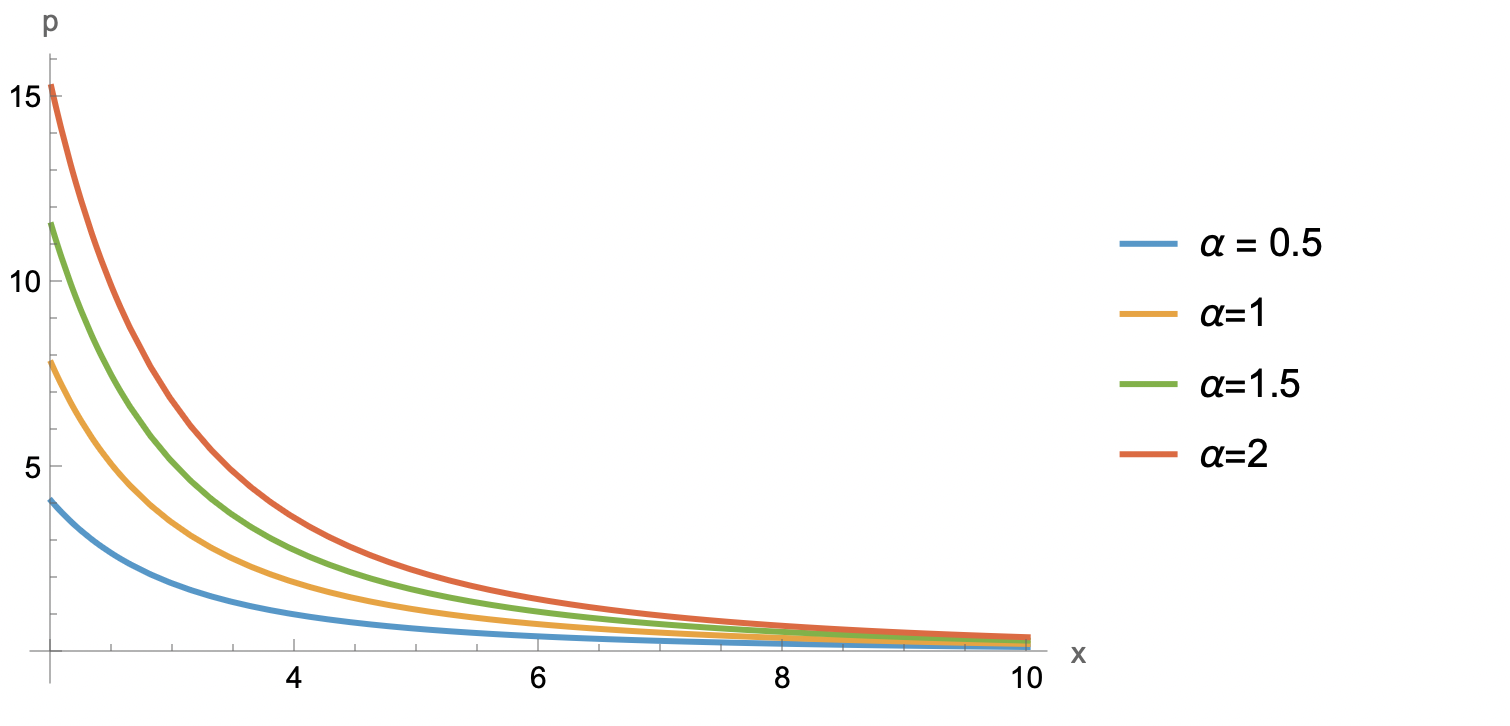} 
\caption{Plot of the pressure  $p$, (\ref{eq-2}),  against $x=r^2$, with the gravitational potential $Z$ and electromagnetic field $E^2$  given by (\ref{eq91}) and (\ref{eq86}) respectively. The parameters are taken to be $m=3$, $N=10$, and $C=1$.} 
\label{figure 4: Pressure} 
\end{figure}

\begin{figure}[t] 
\centering 
\includegraphics[width=1\textwidth]{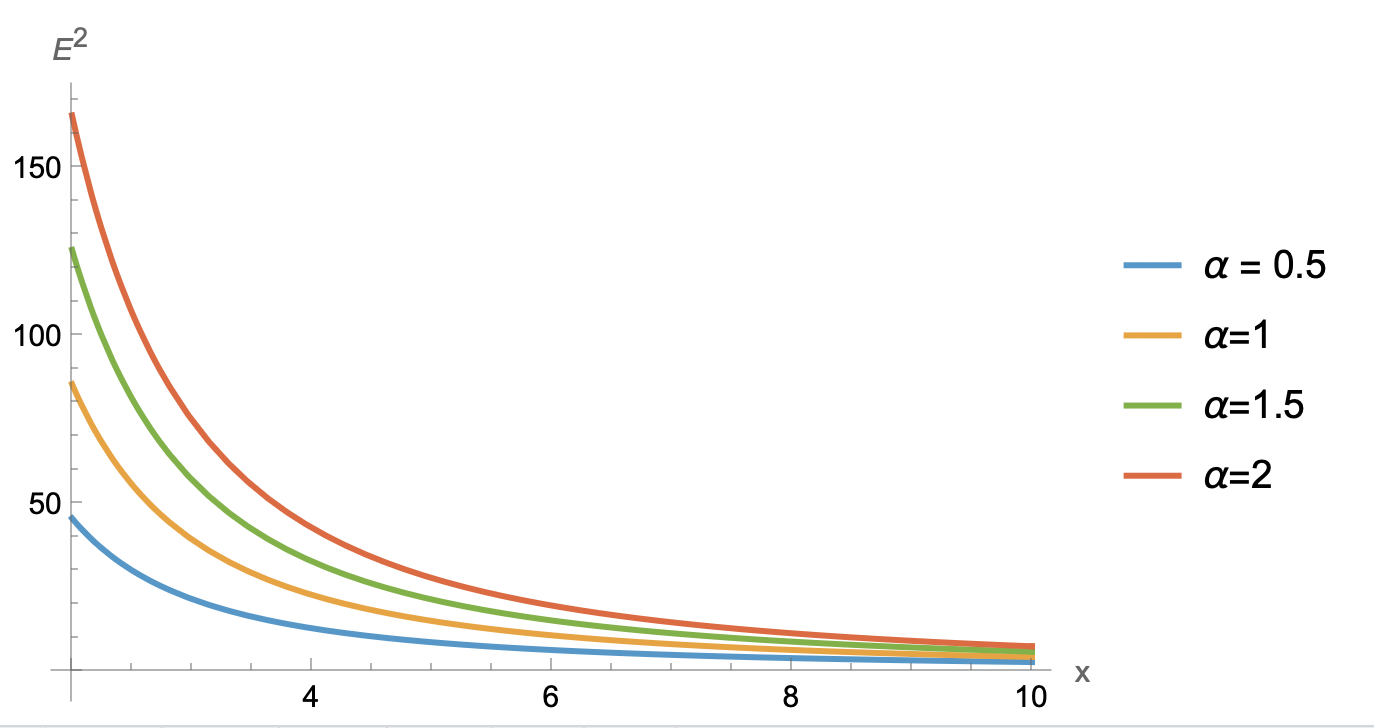} 
\caption{Plot of the electromagnetic field  $E^2$ given by (\ref{eq86}) against $x=r^2$ with $m=3$, and $N=10$.} 
\label{figure 5: Electromagnetic Field} 
\end{figure}

In Figs. \ref{figure 5: Density}--\ref{figure 5: Electromagnetic Field} we  illustrate the density, (\ref{eq-1}), pressure,  (\ref{eq-2}),  and electromagnetic field, (\ref{eq86}), for the explicit solution (\ref{eq91}) with $y$ defined in (\ref{eq58}). We have set $G=c=1$ and $m=3$, $N=10$,  $C=1$ for convenience. In all cases, the quantities decrease as $x=r^2$ increases. While the qualitative behaviour is similar for different values of the Gauss-Bonnet coupling constant $\alpha$, overall the magnitudes are proportional to $\alpha$.
 
\section{Conclusion}
We have studied charged gravitating spheres in EGB gravity. The charged condition of pressure isotropy determines the gravitational behaviour of the model; this equation was first reduced to a canonical Abel differential equation of the second kind. The potential $y=x^m$ was selected as this form generalizes earlier choices. Then separability of the canonical equation leads to two new classes of exact solutions. The first class leads to an explicit form of $Z$ for a range of values of $m$. Interestingly the $y=\sqrt{x}$ model of Naicker {\it et al} \cite{NMB 2023} is not contained in this category of models. The second class depends on a parameter $l$ which ensures separability of the master equation. When $l\neq-\frac{k^2}{4}$ then a category of implicit solutions  for the potential $Z$ exist. The Naicker {\it et al} \cite{NMB 2023} solution with $y=\sqrt{x}$  arises as a special case. When $l=-\frac{k^2}{4}$ then another category of implicit solutions involving the potential $Z$ arises. This category of models involves the Lambert special function. {\it Our analysis demonstrates that the choice of $y=x^m$ leads to a rich family of exact solutions with behaviour distinct from earlier models}. We then matched the interior spacetime, for specific forms of $y$ and $Z$, to the exterior Boulware-Deser-Wiltshire metric. Plots of the energy density $\rho$, pressure $p$ and the electric field in the interior demonstrates physically reasonable profiles. Therefore acceptable charged gravitating spheres in EGB gravity are permitted in the family of new exact solutions obtained in our investigation.  
\section*{Data Availability Statement}
All data that support the findings of this study are included in the article (and any supplementary files).

\section*{Conflict of Interest}
We confirm that no conflicts of interest exist.

\section*{Acknowledgment}
The support of the DSI-NRF Centre of Excellence in Mathematical and Statistical Sciences (CoE-MaSS), South Africa
towards this research is hereby acknowledged (Reference Number: PMDS240612226859). Opinions expressed and conclusions arrived at, are those of the author
and are not necessarily to be attributed to the CoE-MaSS. SDM and KSG thank the University of KwaZulu--Natal for ongoing support.


\begin{thebibliography}{99}
 \bibitem{L1971} Lovelock D, {\it J. Math. Phys.} {\bf 12}, 498 (1971).
        \bibitem{BD1985} Boulware D G, Deser S, {\it Phys. Rev. Lett.} {\bf 55}, 2656 (1985).
        \bibitem{ADMST2009} Anabalon A, Deruelle N, Morisawa Y, Oliva J, Sasaki M, Tempo D, Troncoso R,  {\it Class. Quantum Grav.} {\bf 26}, 065002 (2009).
        \bibitem{CHM2015} Chilambwe B, Hansraj S, Maharaj S D, {\it Int. J. Mod. Phys. D} {\bf 24}, 1550051 (2015).
        \bibitem{HCM} Hansraj S, Chilambwe B, Maharaj S D, {\it Eur. Phys. J. C} {\bf 75}, 277 (2015).
        \bibitem{MHC} Maharaj S D, Hansraj S, Chilambwe B, {\it  Phys. Rev. D} {\bf 99}, 084049 (2015).
        \bibitem{BGS2017} Bhar P, Govender M, Sharma R, {\it Eur. Phys. J. C} {\bf 77}, 109 (2017).
        \bibitem{BG2019} Bhar P, Govender M, { \it Astrophys. Space Sci.} {\bf 364}, 186 (2019).
        \bibitem{MSG2022} Maurya S K, Singh K N, Govender S, Hansraj S, {\it Astrophys. J.} {\bf 925}, 208 (2022).
        \bibitem{MSGR2023} Maurya S K, Singh K N, Govender S,  Ray S, {\it Mon. Not. R. Astron. Soc.} {\bf 519}, 4303 (2023).
        \bibitem{MKCEM2025} Maurya S K, Kumar J, Chaudhary S,  Errehymy A, Mustafa G, Myrzakulov K, {\it Phys. Dark Universe} {\bf 48}, 101857 (2025).
        \bibitem{ZFBA2024} Zubair M, Farooq M, Bhar F, Azmat H, {\it Chin. J. Phys.} {\bf 88}, 129 (2024).
        \bibitem{HM2020}  Hansraj S, Mkhize N, {\it Phys. Rev. D} {\bf 102}, 084028 (2020).
        \bibitem{NMB2023 N} Naicker S, Brassel B P, Maharaj S D, {\it Universe} {\bf 9}, 47 (2023).
        \bibitem{NMB 2023} Naicker S, Brassel B P, Maharaj S D, {\it Eur. Phys. J. C} {\bf 83}, 343 (2023).
        \bibitem{IMB2024} Ismail M O E, Maharaj S D, Brassel B P, {\it Eur. Phys. J. C} {\bf 84}, 1330 (2024).
        \bibitem{MMG2026} Manyathi S L, Maharaj S D, Govinder K S,  {\it Eur. Phys. J. C} {\bf 86}, 702 (2026).
        \bibitem{D1989} Deruelle N, {\it Nucl. Phys. B} {\bf 327}, 253 (1989).
        \bibitem{DF1990} Deruelle N, Farina-Busto L, {\it Phys. Rev. D} {\bf 41}, 3696 (1990).
        \bibitem{PK2013} Padmanabhan T, Kothawala D, {\it Phys. Rep.} {\bf 531}, 115 (2013).
        \bibitem{SMH2003} Stephani H, Kramer D, MacCallum M A H, Hoenselaars C, Herlt E, {\it Cambridge: Cambridge University Press} (2003).
        \bibitem{BD1983} Bannerji R, Durgapal M C, {\it Phys. Rev. D} {\bf 27}, 328 (1983).
        \bibitem{PZ2018} Polyanin A D, Zaitsev V F, {\it  Boca Raton: CRC Press} (2018).
        \bibitem{CGHJK1996} Corless R M, Gonnet G H, Hare D E G, Jeffrey D J, Jeffrey D J, Knuth D E, {\it Adv. Comp. Math.} {\bf 5}, 329-359 (1989).
        \bibitem{MB2021} Maharaj S D,  Brassel B P,  {\it Class. Quantum Grav.} {\bf 38}, 195006 (2021).
        \bibitem{d03} S.C. Davis, {\it Phys. Rev. D} {\bf 67}, 024030 (2003).
        \bibitem{BMG2023}  Brassel B P, Maharaj S D, Goswami R, {\it Class. Quantum Grav.} {\bf 40}, 125004 (2023).
     \bibitem{W1986} Wiltshire D L, {\it Phys. Lett. B} {\bf 169}, 36 (1986).
 \end{thebibliography}
\end{document}